# Optimizing the design of food packaging containing phase-change material using experimental and numerical approaches

H.M. Hoang[1✉], A. Delahaye[1], J. Rassy[1], J.E. Maigret[2], D. Lourdin[2], S. Haouache[2], I. Capron[2], L. Fournaison[1]

[1] Univ Paris Saclay, INRAE, FRISE, F-92761 Antony, France

[2] INRAE, UR BIA, F-44316, Nantes, France

Abstract

Integrating Phase Change Material (PCM) into food packaging has been identified as a solution for improving its performance of maintaining product temperature during temperature breaks. Several major issues still need to be addressed to develop this solution: choice of PCM, its encapsulation and phase-change temperature. The bulk PCM configuration with a higher energy density offers better performance but presents a significant risk of PCM leakage. An experimental set-up was developed to study the thermal behaviour of PCM (tetradecane) encapsulated with chitin particles for Pickering-type stabilisation in bio-sourced starch films and compare with bulk configuration. The experimental results permit the validation of a thermal model for bulk PCM and microencapsulated PCM in a starch film. The model was used to simulate variations in phase-change temperature. It was found that the optimal melting temperature range depends on both the ambient temperature and the threshold. The optimal melting temperature range is between 0 and 6 °C for a 4 °C threshold. Unlike previous studies, this work proposed biobased stabilization solutions and tested various configurations using PCM for food packaging design optimization. The use of an air gap inside the food packaging improves the performance only slightly. Increasing the number of films enhances the stored energy while using PCMs at different phase change temperatures can offer high potential for maintaining product temperature.

✉Corresponding author: Tel: 33 1 40 96 65 02 Fax: 33 1 40 96 60 75
e-mail: hong-minh.hoang@inrae.fr

# Nomenclature

| | |
|---:|---|
| $Bi$ | Biot number |
| $c_p$ | Heat capacity, $J.kg^{-1}.K^{-1}$ |
| $e$ | Film thickness, m |
| $h$ | Convective heat transfer coefficient, $W.m^{-2}.K^{-1}$ |
| $L_f$ | Enthalpy of phase change, $kJ.kg^{-1}$ |
| | Heat conductivity, $W.m^{-1}.K^{-1}$ |
| $m$ | Mass, kg |
| $N$ | Number of mesh points |
| *PCM* | Phase Change Material |
| *PETG* | Polyethylene terephthalate glycol |
| *prod* | Product |
| | Density, $kg.m^{-3}$ |
| $S$ | Heat transfer surface, $m^2$ |
| $t$ | Time, s |
| $T$ | Temperature, °C |
| | Phase change temperature, °C |
| *TD* | Tetradecane |
| $V$ | Volume, $m^3$ |
| $x$ | Dimension of the plate thickness, m |
| | Time discretisation, s |
| | Spatial discretisation of the wall, m |

## Subscript

| | |
|---|---|
| ae | air outside the box |
| ai | air inside the box |
| ext | outside the box |
| i | inside the box |
| l | liquid |
| pe | outer wall |
| pi | inner wall |
| pr | product |
| s | solid |
| thre | threshold |

# 1. Introduction

Many foods need to be kept below a specific temperature to preserve their quality: 4 – 8 °C for perishable goods, even 2 °C for more sensitive products such as meat and fish. Indeed, temperature has the greatest impact on the shelf life of perishable foods, meaning that if the temperature is too high, the food is spoiled and if it is too low, it creates cold injury (Mercier, Mondor et al. 2019). Appropriate packaging and a well-controlled cold chain, including the logistical operations involved in transporting and storing foodstuffs from the factory to the consumer, helps maintain product temperature below the required threshold. However, during certain operations, such as transit between a refrigerated vehicle and a cold store in a supermarket, products may be at a temperature above the threshold and there is a break in the cold chain. Twelve percent of the transported product presented an average temperature above the recommended value (Loisel, Duret et al. 2021). This break can highly impact the product shelf life and quality leading to health problems and food waste with significant economic and environmental impacts.

One approach to slowing down product heating is to use phase change materials (PCMs), which can change their physical state from solid to liquid within a limited temperature range, thereby absorbing heat and mitigating temperature rise. The choice of PCM depends on various criteria such as thermodynamic, kinetic, chemical and economic criteria. Based on these criteria, PCMs should have a melting point within the desired operating temperature range, a high latent heat of fusion per unit mass, a high specific heat to provide additional sensible heat storage, and a high thermal conductivity to ensure efficient heat transfer kinetics. Additionally, PCMs should show chemical stability, noncorrosiveness, nontoxicity, and nonflammability (Abhat 1983). Among the PCMs families, paraffin is currently used for cold energy storage due to its good latent heat with melting temperature ranging between 4 and 80 with high chemical stability.

Experimental studies and modelling of the thermal behaviour of products placed in an isothermal box containing PCM have been developed to study the influence of the material and its geometry (Leducq, Ndoye et al. 2015). Many works have been carried out on the benefits of PCM in terms of maintaining food temperature during temperature breaks (Azzouz, Leducq et al. 2008, Hoang, Leducq et al. 2015, Leducq, Ndoye et al. 2015, Ben-Abdallah, Leducq et al. 2019). For example, the addition of an eutectic blend of soybean oil and tetradecane as an organic-based PCM in an expanded polypropylene box can increased its ability to control temperature, reduced the level of microbial contamination and therefore increased the shelf life of the product (beef) (Singh, Gaikwad et al. 2018). However, these works are mainly concerned with the use of PCM in isothermal boxes (Leungtongkum, Flick et al. 2022) and few studies have been carried out on the direct incorporation of PCM into packaging.

The integration of PCM into packaging requires encapsulation techniques to protect PCM from leaking in their liquid state. These techniques are classified as macro-encapsulation (size of the envelope material > 1cm) and micro/nano-encapsulation (size < 1 cm) (Zhang, Hu et al. 2024). The micro-encapsulated PCM with the size of 1-1000 μm, compared to macro-encapsulation, exhibit an homogeneous melting process and can be blended with polymers to form a PCM flexible films (Shi, Qin et al. 2021). Microencapsulation techniques could be categorized into 3 ways: physical (spray drying, electrohydrodynamic processes), physical–chemical (coacervation, sol-gel encapsulation), chemical (interfacial polymerizations, suspension, emulsion…) (Huang, Zhu et al. 2019). Şahan and Paksoy (2018) developed a shapeable polymer composite with PCM capsules by emulsion polymerization. The PCM was encapsulated in two different kinds of shell and then into polymers to form the film shape. They showed the good ability to store energy and the durability of the film after phase change cycles. Tas and Unal (2021) reported the incorporation of PCM into nanocomposite flexible films that can be used for cold storage of food. The PCM was mixed with a stabilizing agent and then was homogenized and melted with the polyethylene (PE) polymer to form the nanocomposite films with 20 wt% PCM and 80 wt% of PE. They found that the nanocomposite films has delayed the warming of the meat ball to reach 15 °C by 20 min. A recent study has explored the possibility of incorporating PCM in the form of microdroplets stabilized by bio-sourced nanoparticles preventing the use of surfactant. Such emulsions known as Pickering emulsions are highly stable since the solid shell that preserve the droplets from coalescence is irreversibly adsorbed at the interface (Perrin et al., 2014). Such emulsion can, for example, resist to centrifugation without breaking. These capsules are integrated in a starch film with a high volume fraction of PCM up to 45 % (Jiménez-Saelices, Trongsatitkul et al.

2020). It should be noticed that starch is considered to be one of the most biodegradable polymer for future bioplastics due to its sustainability and low cost.

Few modelling works have been developed to predict the performance of food storage or transport containing PCM. Two main approaches have been developed for modelling phase change processes. The first approach named “interface tracking method” tracks the position of the solid–liquid interface during the phase change by solving the Stefan problem (Van Riet, Beyne et al. 2026). This approach assumes that the phase change occurs at a well-defined temperature, a condition that is valid only for pure materials. The second approach, called the “enthalpy method”, is based on the energy balance equation (Lissner, Tissot et al. 2016, Dufour, Hoang et al. 2017). The phase change is modelled by varying the material properties, particularly enthalpy or heat capacity, over a temperature range of several degrees during which the phase change occurs. This approach is more appropriate for composite or impure materials. Several modelling studies were developed for processes using PCM in the cold chain and its equipment. For example, Schalbart, Leducq et al. (2015) studied the integration of a PCM tank in a warehouse for energy management purposes (reduction of energy consumption and stabilization of food temperature), the phase change was modelled using the apparent heat capacity method, a variation of the enthalpy method. Alzuwaid, Ge et al. (2016) investigated the use of PCM in a display cabinet to reduce the temperature fluctuations during defrost periods. Their approach combined the enthalpy method for phase-change modelling with a Computational Fluid Dynamics (CFD) model to simulate airflow and heat transfer within and around the cabinet. With regard to the design of the PCM integrated packaging, Rahimi-Khoigani, Hamdami et al. (2023) proposed a new design in which PCM is placed inside an aluminum cavity, the heat transfer was enhanced by fins. Several modelling methods were proposed by (Leungtongkum, Laguerre et al. 2024) to address practical issues encountered during food transport such as the choice of PCMs amounts and their arrangement. While these works were developed for macro-encapsulation case studies, the modelling of a micro-encapsulated PCM plate (Rubitherm RT5 encapsulated in polycaprolactone PCL) was developed by (Hoang, Leducq et al. 2015). A better thermal buffering capacity of the encapsulated PCM material compared to a standard one (cardboard) was observed. While dynamic temperature fluctuations or multiple thermal cycles were considered in several studies (East, Smale et al. 2009, Margeirsson, Pálsson et al. 2012, Navaranjan, Fletcher et al. 2013, Paquette, Mercier et al. 2017), other practical factors in the real cold chain such as humidity and vibration were not investigated.

Several research gaps concerning PCM packaging models still remain. The first gap is related to the use of the models for investigating PCM selection and its thermal properties, in particular the phase change temperature: is it better to choose a material with a phase change temperature below or above the threshold temperature? The second gap concerns the application of the models to examine the changes of design, for example, could the use of two PCMs with different phase change temperatures or an air gap improve the performance?

This study proposes first an original experimental approach to test the product temperature variation during the heating cycle in the presence of PCM incorporated in starch films; the elapsed time during which the product temperature remained below the mandatory food preservation temperature threshold was chosen as the performance criterion. A model to assess the potential use of PCM in food packaging applications to reduce the impact of cold chain breaks on the product was developed and validated experimentally. This model was then used to investigate the variation in phase change temperature and several designs using PCMs with different phase change temperatures or air gap to identify an ‘optimal’ packaging configuration. This study aims to experimentally validate a thermal model for PCM-integrated starch films and optimize packaging design configurations.

## 2. Materials and method

### *2.1.* Experimental investigation

This experimental study aimed to evaluate the potential use of PCM incorporated in starch films for maintaining product temperature during the heating process. The bulk PCM configuration, representing the maximum energy storage capacity, was also studied. An experimental device was developed and composed of the following elements:

- PCM test boxes allow the integration of starch films or PCM in bulk and contain a test product (methylcellulose) (cf. section 2.1.3)
- A thermal chamber TENNEY brand (model TJR CE-NY-F4T) with an operating temperature between -75 °C and 200 °C, allowing the production of temperature cycles: cooling – heating.

• A measurement unit with calibrated thermocouples (uncertainty ± 0.1 °C) monitored by a computer.

The PCM, films and test boxes are described as follows.

### 2.1.1. PCM

Tetradecane (TD, = 5.83 °C, $L_f$ = 252.6 $kJ.kg^{-1}$) was chosen as the reference PCM to assess the technology. Its melting temperature corresponds to the range of storage temperature for food products. The effect of varying on product temperature during a heating process will be discussed in the result section.

### 2.1.2. Composite starch & PCM films

Starch films were prepared in 3 steps. First the Pickering emulsion consisting of PCM droplets stabilized by chitin nanocrystals (ChiNC) was prepared based on the process described by Jiménez-Saelices et al., 2020. The ChiNC suspension at 10 g/L in water 20 mM NaCl and pH below 5 (HCl 10 mM) was mixed with PCM in a ratio 80/20 and stirred for 4 minutes using a rotor/stator at 10,000 rpm, then sonicated for 4 minutes (Amplitude 2, 2s ON/ 1s OFF, 1/2' probe). The resulting emulsion being highly stable was centrifuged at 10,000 g for 10 minutes without disruption. The PCM being less dense than water, the emulsion creamed concentrating the PCM fraction at the surface. The supernatant was recovered with a PCM concentration around 74 vol%.

The PCM emulsion is then added to starch, a precise quantity of water was added in order to reach a total amount of 45 wt% of water and mixed gently with a spatula. About 8 g of this mixture of PCM emulsion stabilized by ChiNC into the potato starch matrix is finally poured in a 5x5 cm and 2 mm thick metal mould in order to be placed in the test box and introduced into a press of thermomoulding (Pinette, France), heated at 95 °C during 10 min at 200 bar. Films formed by thermomoulding were kept in the mould under pressure until the temperature drops to room temperature. Three types of films were produced in this study: starch alone (0 % TD), starch with Tetradecane at 5 % and 15 % mass fraction (5 %TD and 15 %TD). The films (Figure 1) were stored at relative humidity of 59 % in order to stabilize their water content around 11 wt%.

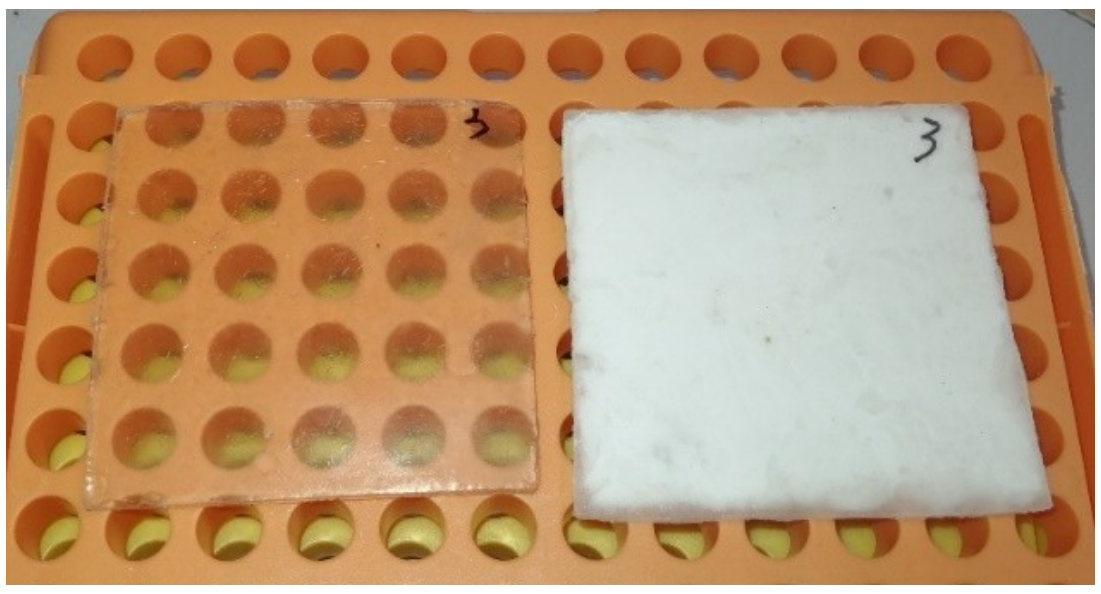

Figure 1: Example of studied starch films: starch alone with 0 % TD (left) and with 15 % TD (right)

Specific measurements were performed to characterize the phase change temperature, the latent heat and the conductivity of this composite material.

#### 2.1.2.1 Phase change temperature and latent heat

The phase change temperature $Tf$ and the heat of fusion $Lf$ were measured by Differential Scanning Calorimetry (DSC Q100: TA Instruments – Waters SAS) through a ramp from -30 °C to 30 °C at a rate of 3 °C/min measurements for the three cases, Tetradecane TD bulk, films with 5 %TD and 15 % TD. The measured sample consisted of 25 mg of the film.

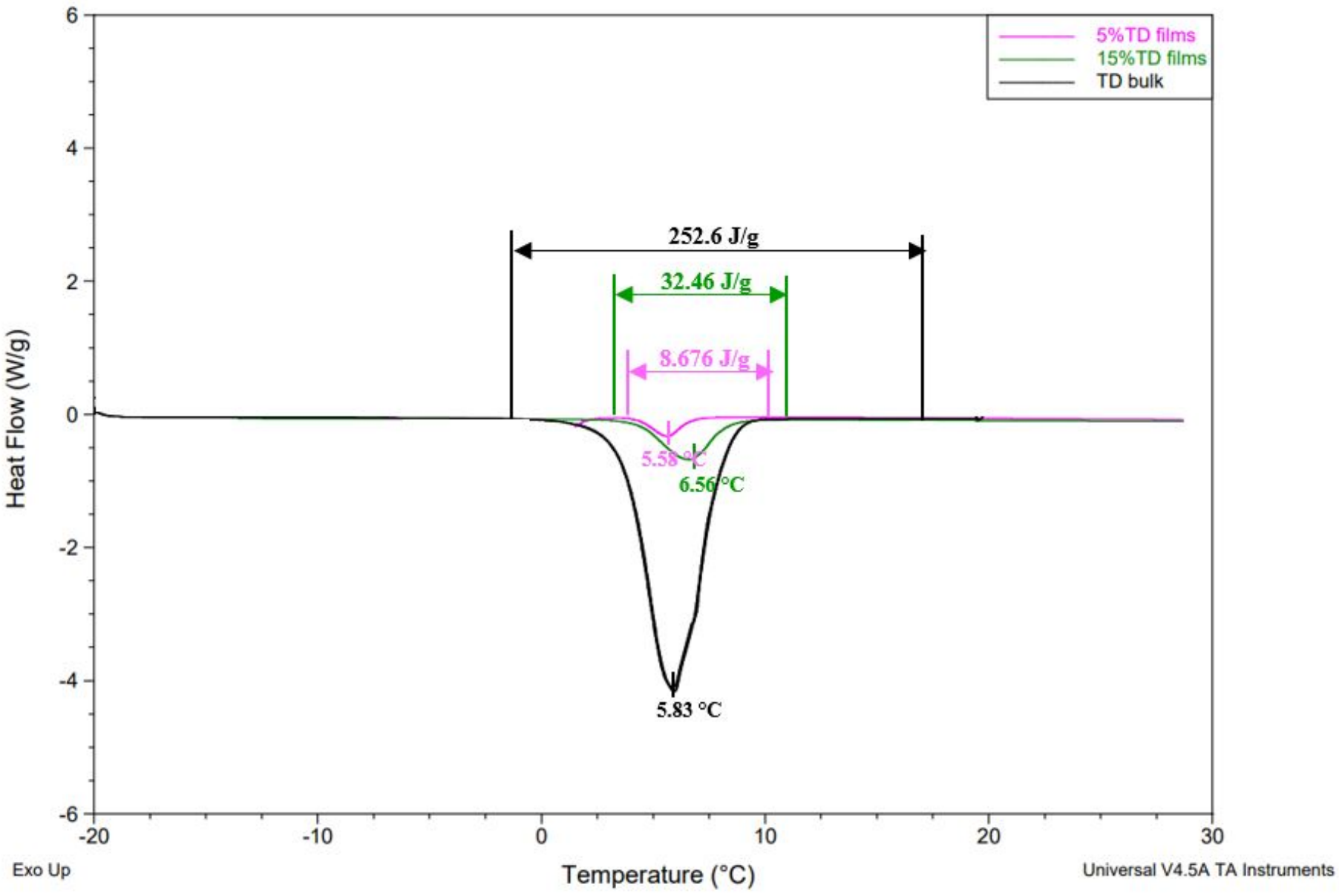

Figure 2: Results from DSC test during heating process

Figure 2 shows an example of DSC results for 5 %TD films, 15 %TD films, and the bulk TD. The melting temperature of the TD is 5.83 °C with a latent heat of 252.6 J/g. The melting temperature of the TD in the films is within an acceptable range compared to that of the bulk TD: a shift of the temperature in the film is observed at 5.58 and 6.56 °C for 5 %TD and 15 % TD respectively. The values of 8.67 and 32.46 J/g were obtained for the measure of the heat of fusion for 5% and 15% TD respectively.

#### 2.1.2.2 Heat conductivity

The heat conductivity of the films with or without TD was measured using the C-THERM Trident Instrument. The thermal conductivity variation with temperature of 0 %TD, 5 %TD and 15 %TD. 0 %TD films have a thermal conductivity of 0.036 which is close to that of air (0.025 ) and is stable over the range of temperature between 0 and 18 °C. The thermal conductivities of 5 %TD and 15 %TD are in the range of (0.22-0.24) and (0.2-0.22) , respectively. This variation is due to the droplet’s distribution heterogeneity in the film, as the manufacturing procedure does not ensure complete homogeneous dispersion of the PCM. The film conductivity slightly decreases with an increase of PCM fraction.

### 2.1.3. Test boxes

Several test boxes made from polyethylene terephthalate glycol (PETG) of cubic shape, 5 cm on each side, have been manufactured by 3D printing (extrusion nozzle temperature: 245 °C, build plate temperature: 85 °C, infill density: 100%, layer height: 0.15 mm, nozzle diameter: 0.4 mm). Two types of boxes have been designed (Figure 3), one allows the integration of the films (thickness 2 mm) in the 4 side walls, the other the bulk PCM in the air gap (thickness 3 mm). A test product of methylcellulose was placed in the center of the box with dimensions (3 cm $\times$ 3 $cm$ $\times$ 2 $cm$); this material was chosen because it has thermal properties close to those of food. A support with 4 elastics bands and 2 insulated lids (top and bottom) were used to maintain the films around the box and to limit heat transfer through the top and bottom walls of the box. The thermal properties of the used materials are reported in Table 1.

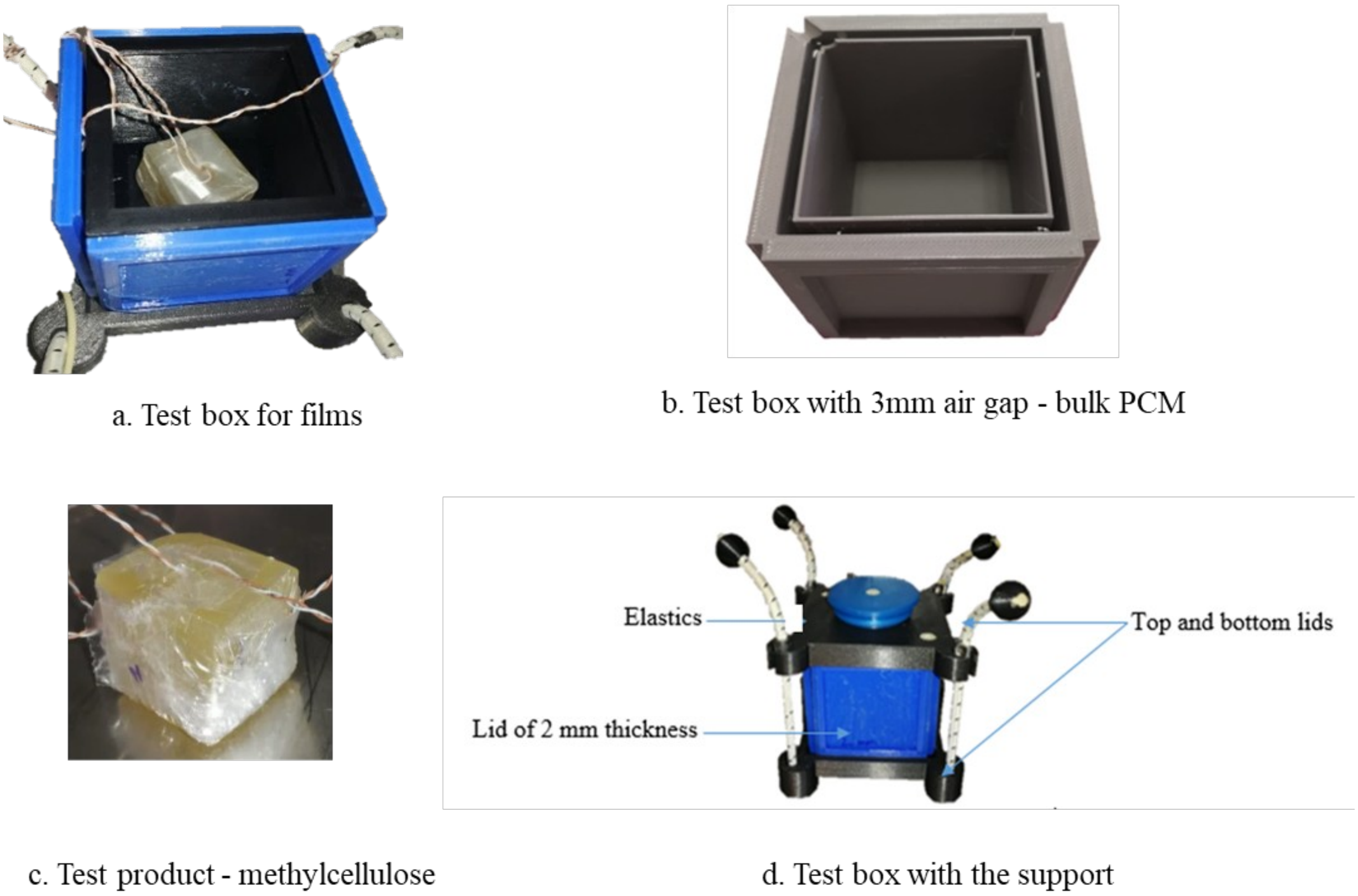

Figure 3: Test boxes for films (a) and for bulk PCM (b), test product (c) and test box with the support (d)

Table 1. Thermal properties of the different materials

| | | | | | |
|---|---|---|---|---|---|
| TD (bulk) | 252.6 | 5.83 | 760 (liq) | 2180 (liq) | 0.15 (liq) |
| | | | 880 (sol) | 1680 (sol) | 0.20 (sol) |
| 5% TD | 8.676 | 5.58 | 1069 (liq) | 1356 (liq) | 0.22 (liq) |
| | | | 1076 (sol) | 1373 (sol) | 0.24 (sol) |
| 15% TD | 32.46 | 6.56 | 1028 (liq) | 1452 (liq) | 0.20 (liq) |
| | | | 1053 (sol) | 1388 (sol) | 0.22 (sol) |
| PETG | - | - | 1270 | 1170 | 0.34 |
| Methylcellulose | - | - | 1185 | 3372 | 0.49 |

### 2.1.4. Box instrumentation and experimental protocol

As shown in Figure 4, six T-type thermocouples were placed at different positions to record the temperature evolution: test product (center T1, top surface T2), wall (inner T3, outer T5), PCM bulk or film surface (T4) and surrounding air in the thermal chamber (T6).

The starch films or the PCM in bulk and methylcellulose are first weighed and then added to the box. A test product of methylcellulose is placed in the center of the box, and the whole is inserted in the thermal chamber at 20 °C. When the core temperature of the product is stabilized at 20 °C, a cooling cycle is started by setting the chamber temperature at -0.6 °C to ensure that the PCM is completely solidified and the product temperature is at 0 °C. Once the system is stable at 0 °C, a heating process will begin by setting the chamber temperature to 20 °C. When the product reaches 20 °C the test is stopped. The temperatures are recorded, in the product, in the box and in the chamber during all the experiment, including cooling and heating as shown in Figure 4.

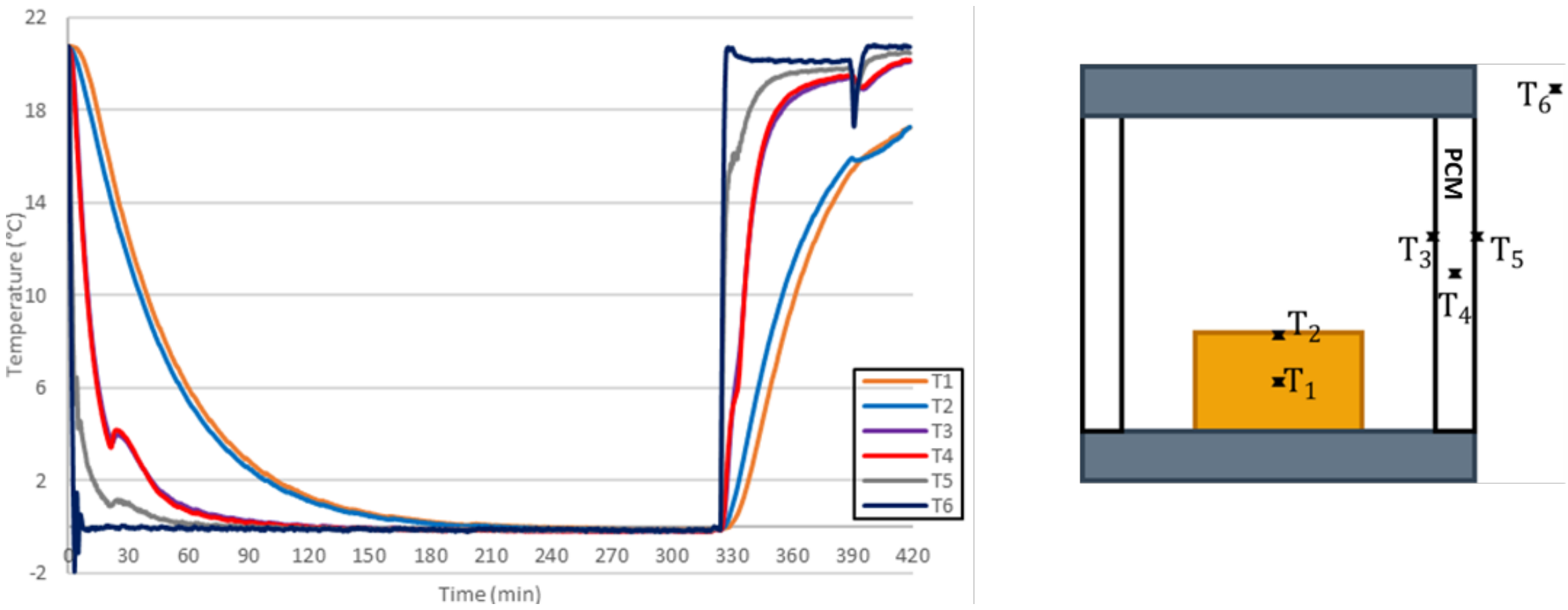

Figure 4: Temperature profiles given by the six T-type thermocouples placed at different positions

### 2.1.5. Assessment of data variability in experimental data

The uncertainty of the thermocouples is ± 0.1 °C.

For each experimental condition, three repetitions were performed. The evolution of product and bulk PCM or film 15 % TD temperatures in the three repetitions during the heating process is shown in Figure 5. The difference among repetitions is noticeable for the PCM temperature in the configuration using bulk PCM, particularly during the solid – liquid phase change. This could be due to a slight difference in the position of the thermocouple within the bulk PCM (3 mm thickness). The temperature behaviours of the product and the film 15 % TD were similar across the three repetitions.

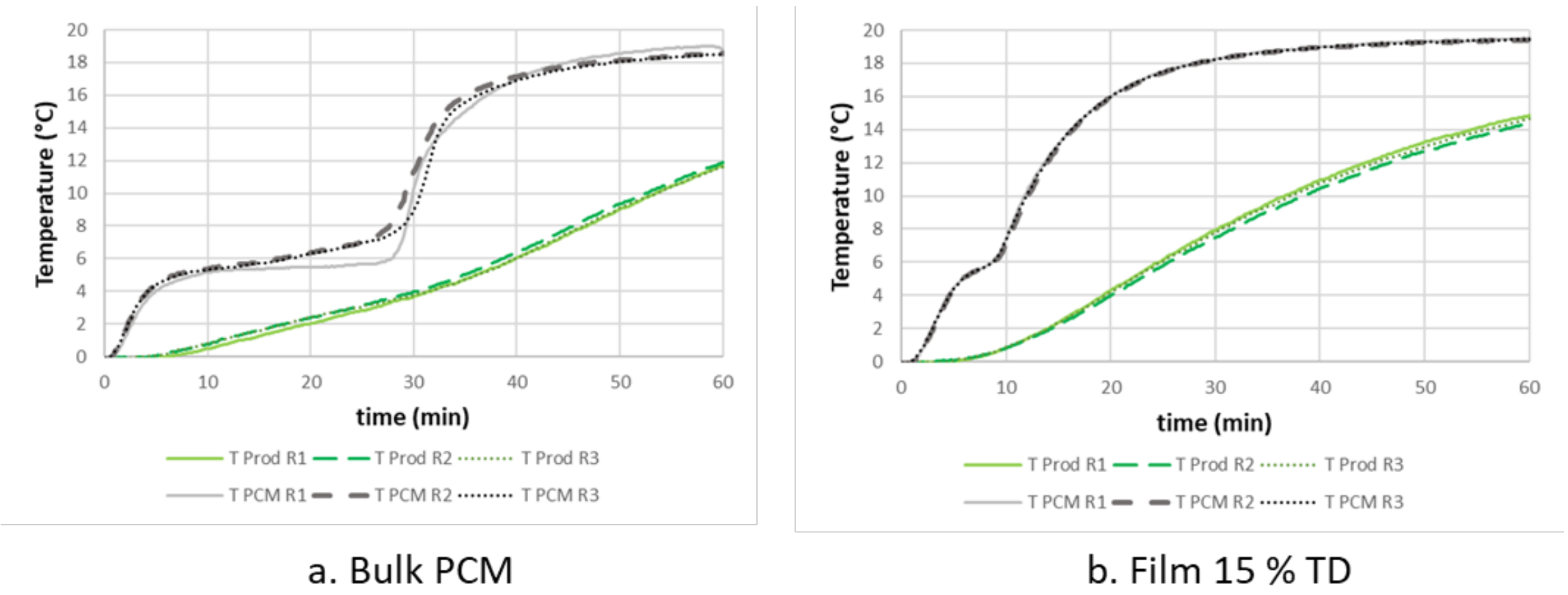

Figure 5: Temperature of the product and bulk PCM (a) or film 15 % TD (b) in 3 repetitions

In order to assess the data variability, the values of *RMSE* (equation 1, in °C) of the product and PCM temperatures were evaluated among repetitions, the results were shown in Table 2. The strongest variability was obtained for bulk PCM temperature between repetitions 1 and 3 with $RMSE(T_{1,3})=0.65$ °C which is much higher than the uncertainty of the thermocouples (± 0.1 °C). The variability related to product temperature is around 0.2 °C. A small variability between repetitions was observed for the film 15 % TD temperature, with an *RMSE* less than 0.1°C.

(1)

Where $T$ (°C) is the temperature of product, bulk PCM or film, $j$ and $k$ are the repetition indices (1, 2 or 3), $i$ is the point index, and N is the number of measurement points (N=361 for 1 hour with a time step of 10 seconds).

Table 2. (°C) of product or PCM/film temperatures

| Configuration using bulk PCM | | | | Configuration using film 15 % TD | | | |
| --- | --- | --- | --- | --- | --- | --- | --- |
| Product temperature | | Bulk PCM temperature | | Product temperature | | Film temperature | |
| $RMSE(T_{1,3})$ | $RMSE(T_{2,3})$ | $RMSE(T_{1,3})$ | $RMSE(T_{2,3})$ | $RMSE(T_{1,3})$ | $RMSE(T_{2,3})$ | $RMSE(T_{1,3})$ | $RMSE(T_{2,3})$ |
| 0.20 | 0.21 | 0.65 | 0.52 | 0.16 | 0.24 | 0.05 | 0.08 |

The results of the repetitions, in terms of maintaining the temperature of a test product during heating, are shown in Table 5.

## *2.2.* Thermal modelling

### 2.2.1. System of equations

A system of equations was developed comprising the heat balance equations for the product and for the different parts of the wall (inner wall, bulk PCM/film and outer wall).

Equation 2 represents the heat balance for the test product.

(2)

Where (kg) is the mass of the test product, ($J.kg^{-1}.K^{-1}$) the heat capacity of the product, (°C) the product’s temperature, $t$ (s) the time, ($W.m^{-2}.K^{-1}$) the heat transfer coefficient between the product and air inside the box, ($m^2$) the heat transfer surface between the product and air inside the box and (°C) the air temperature inside the box.

The heat balance on the outer wall (Figure 6) is described by equation 3: the convective heat transfer with the air outside the box and the conductive heat transfer with the PCM are considered.

(3)

Where (kg) is the mass of outer wall, ($J.kg^{-1}.K^{-1}$) the heat capacity of the outer wall, (°C) the outer wall’s temperature, ($W.m^{-2}.K^{-1}$) the heat transfer coefficient between the outer wall and surrounding air, ($m^2$) the heat transfer surface between the outer wall and surrounding, (°C) the surrounding air temperature, ($W.m^{-1}.K^{-1}$) the PCM’s conductivity, (m) the PCM’s thickness, ($m^2$) the heat transfer surface between the outer wall and the PCM and (°C) the PCM temperature.

A 1D heat transfer model was developed for the wall which is discretized into N nodes (Figure 6). The nodes between 1 et $i_{ex}$ correspond to the outer wall, between $i_{ex}+1$ et $i_{ex}+i_p$ correspond to the film or bulk PCM and between $i_{ex}+i_p+1$ et N correspond to the inner wall. Each node is attributed to a temperature and thermal properties according to its type of material (heat capacity $C_{pi}$, density et heat conductivity $\lambda_i$, cf. Table 1). Except for $i=1$ or N where there is heat exchange by natural convection with the air, the other nodes are associated with the following heat balance equation. The heat transfer by convection between the PCM in liquid state and the wall was not considered.

(4)

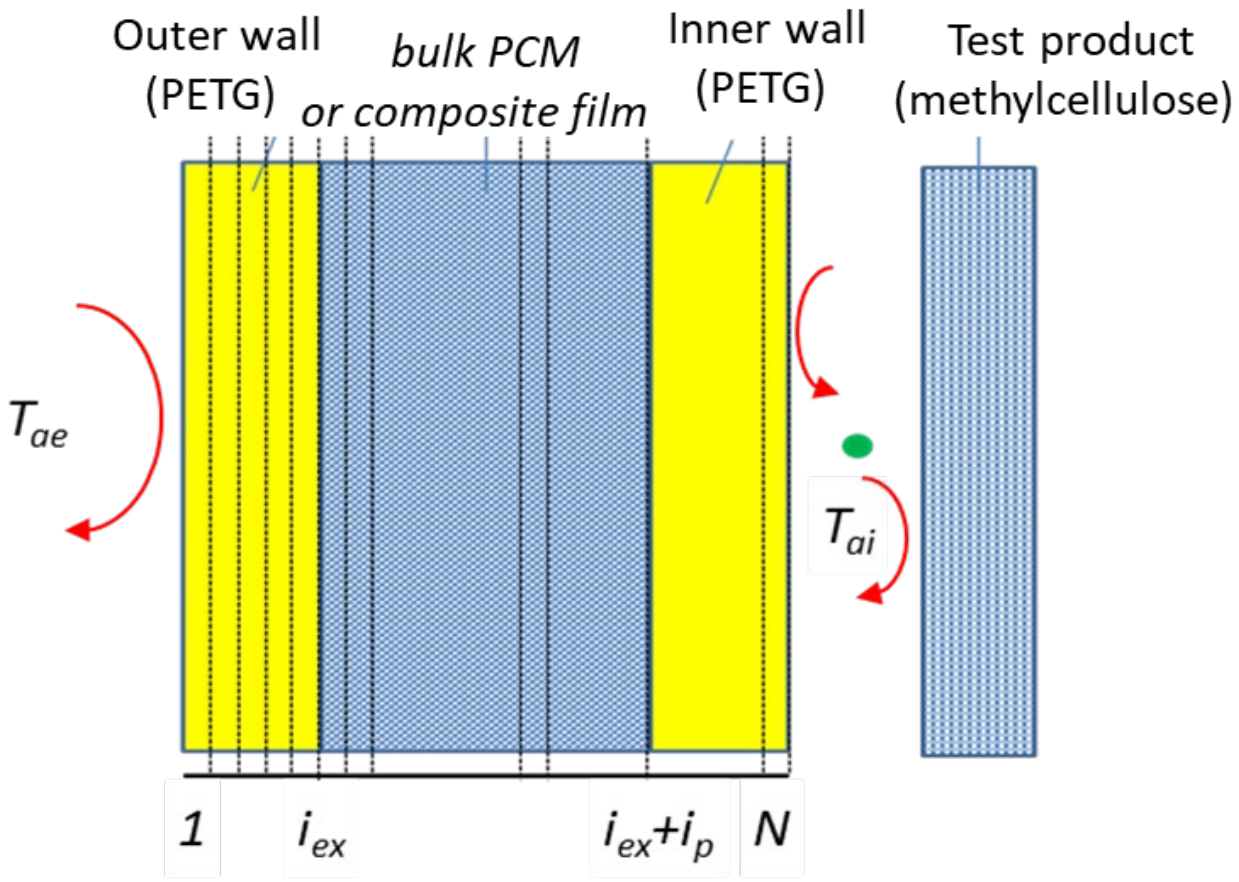

Figure 6: Discretization scheme of the wall of the box

For the bulk PCM / film layer, an additional treatment was applied to model the phase change. The approach using the apparent heat capacity or “apparent Cp”, one of the variants of the enthalpy method, was chosen for its simplicity (Dufour, Hoang et al. 2017). It is assumed that the phase change occurs over a temperature range [$T_f – dT$, $T_f + dT$] and corresponds to a significant increase in thermal capacity. Unlike interface tracking methods, where determination of the interface position is required, the apparent Cp method uses the temperature - dependent variation of thermo-physical properties ($\rho(T)$, , et $C_p(T)$); these variations are taken into account in equation (4). The following equations describe the variation of the heat capacity as a function of temperature $C_p(T)$, during phase change.

- For and

(5)

- For and

(6)

The use of function provides a variation in $C_p(T)$ close to that observed by DSC measurement. The same type of variation is applied for the density and the heat conductivity during phase change. A value of dT = 0.3 °C was used in the current model. This value was chosen after several tests in which dT was varied from 0.1 to 1 °C.

An analysis of Biot number (equation 7) was performed for the product.

(7)

Where $(W.m^{-2}.K^{-1})$ is the heat transfer coefficient between the product and air inside the box, (m) the characteristic length of the product and $(W.m^{-1}.K^{-1})$ the product’s conductivity.

With $h_i$ = 12 $W.m^{-2}.K^{-1}$, 0.0043 m and = 0.49 $W.m^{-1}.K^{-1}$, a value of Bi = 0.1 was obtained. Then, it was assumed that there was no spatial variation of temperature in the product.

Finally, a system of N+2 equations was established: N nodes for walls and bulk PCM/film, 2 equations for test product and internal air inside the box.

(8)

Where A is a matrix [N+2, N+2], B and X are vectors [N+2, 1].

$$
A = \begin{pmatrix}
\frac{m_{pr}C_{p,pr}}{\Delta t} + h_i S_{pr,ai} & -h_i S_{pr,ai} & 0 & 0 & 0 & 0 & ... & 0 \\
-h_i S_{pr,ai} & \frac{m_{ai}C_{p,ai}}{\Delta t} + h_i S_{pr,ai} + h_i S_{pi} & -h_i S_{pi} & 0 & 0 & 0 & ... & 0 \\
0 & -h_i S_{pi} & \frac{dV\rho C_p}{\Delta t} + \frac{\lambda S_{pi}}{\Delta x} + h_i S_{pi} & -\frac{\lambda S}{\Delta x} & 0 & 0 & ... & 0 \\
0 & 0 & -K & (1+2K) & -K & 0 & ... & 0 \\
... & ... & ... & ... & ... & ... & ... & ... \\
0 & ... & 0 & 0 & -K & (1+2K) & -K & 0 \\
... & ... & ... & ... & ... & ... & ... & ... \\
0 & 0 & 0 & ... & 0 & -K & (1+2K) & -K \\
0 & 0 & ... & ... & .... & 0 & -\frac{\lambda S_{pe}}{\Delta x} & h_{ext} S_{pe} + \frac{\lambda S_{pe}}{\Delta x} + \frac{dV\rho C_p}{\Delta t}
\end{pmatrix} \quad (9)
$$

With (see equation 4)

(10)

The output of the model is the vector X which contains the temperature of product, PCM/film and walls from every time steps.

(11)

It was solved using the implicit formulation for time discretization for better numerical stability. The choice of time step was made by analyzing the results of tests using progressively smaller time step and 0.1 s was chosen.

*Boundary and initial conditions*

One boundary condition was used for (°C) the surrounding air temperature (equation 10, last line): the experimental values (°C) were used for every time steps *t*.

= (12)

Concerning initial conditions, the initial temperatures at t = 0 s, of products, PCM and wall were used to initialize the product, PCM and walls temperature respectively.

The parameters used in the models are listed in Table 3.

Table 3. Parameters of the models

| Parameters | Values | Sources |
| --- | --- | --- |
| Dimensions of test boxes<br>Length x width x height | 0.062 m x0.062 m x 0.062 m | Measurement |
| Wall thickness | 1 mm | Measurement |
| Dimensions of products<br>Length x width x height | 0.03 m x 0.030 m x 0.02 mm | Measurement |
| Proprieties of materials | Table 1 | Measurement: $L_f$, $T_f$ and $\lambda$<br>Calculated from composition: and |

### 2.2.2. Validation criteria

The validation was performed by calculating the RMSE between the numerical and experimental data.

(13)

Where (°C) is the numerical temperature, (°C) the experimental temperature, $i$ the point index, and N is the number of measurement points (N=361 for 1 hour with a time step of 10 seconds).

## *2.3. Performance criteria*

An important criterion in food packaging design is its ability to maintain the product temperature below a threshold during a temperature break, in order to preserve food safety and organoleptic qualities. For each studied configuration, its performance in terms of maintaining the temperature of a test product during heating is assessed. This performance is measured by the time the product temperature remains below a predefined threshold temperature :

(14)

Where H(x) is the Heaviside step function

(15)

Two threshold temperatures are used in this study, 4 °C and 8 °C, which are common thresholds for food preservation.

For packaging design, other criteria, including practicality issues and cost, are also considered and discussed in this study (see Table 7). The proposed designs (section 3.2.2) use PCM-integrated starch films to eliminate the risk of leakage.

# 3. Result and discussion

## *3.1. Experimental result and model validation*

The thermal evolution of a box containing bulk PCM or a film 15% TD and a test product during heating was analyzed (Figure 7). The box initally at 0 °C was placed in a thermal chamber at around 20 °C at the start of the experiment.

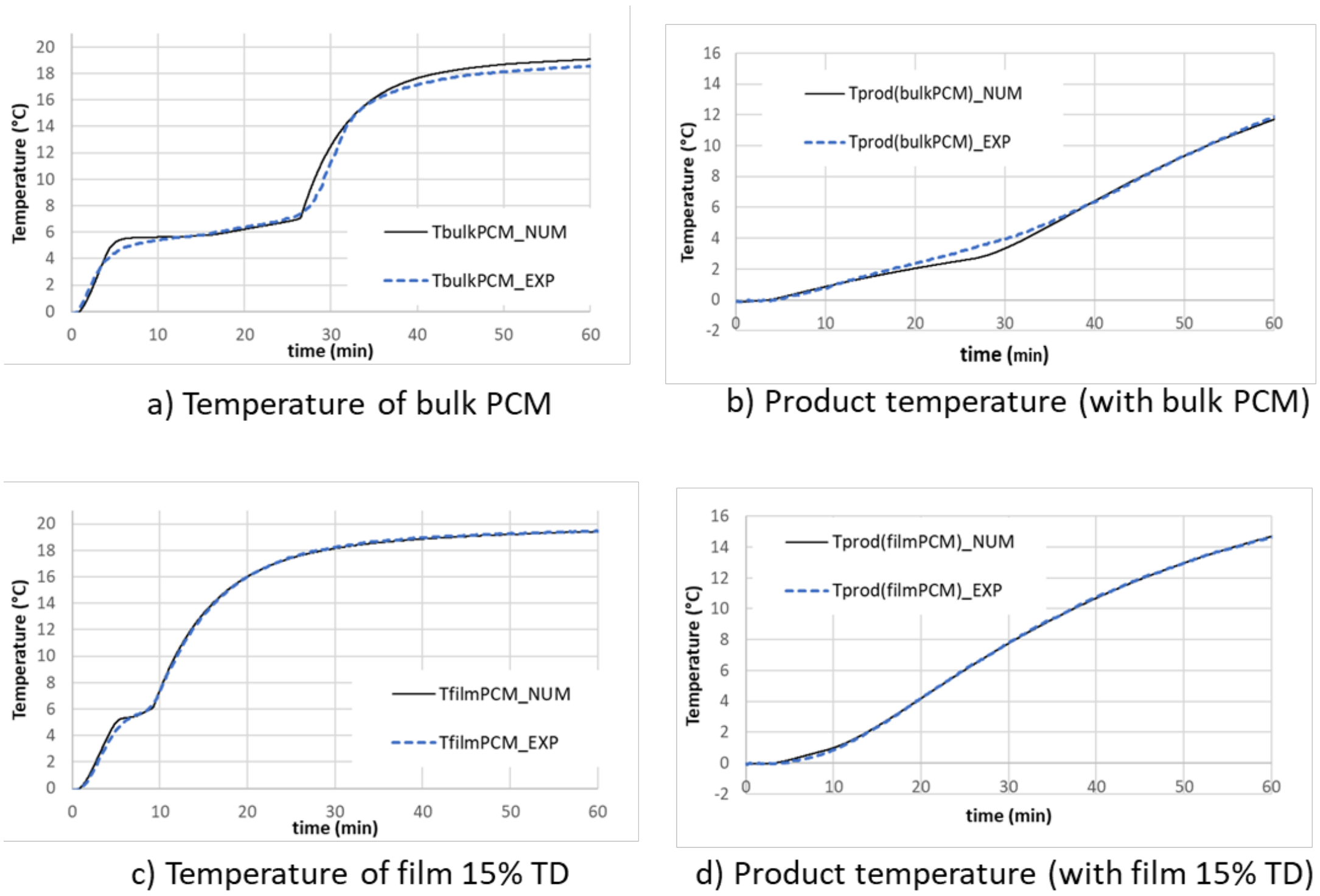

Figure 7: Comparison of numerical and experimental results

The values of from equation 13 for product and PCM/film temperatures are presented in Table 4.

Table 4. for product and PCM/film temperatures

| Configuration | Bulk PCM | film 15% TD |
| --- | --- | --- |
| Product temperature | 0.26 | 0.07 |
| PCM/film temperature | 0.72 | 0.15 |

The differences between experimental and numerical values are higher for the configuration with bulk PCM. However, these differences are of the same order of magnitude as the variability of the experimental data (Table 2). Better prediction with small values was obtained for the configuration with film 15% TD. These results enabled the model to be validated.

A plateau of phase change of tetradecane at around 6 °C can be seen in the temperature curves of the bulk PCM (Figure 7a) and film (Figure 7c). This phase change plateau is longer for the configuration with bulk PCM: the latent heat enthalpy is much higher for bulk PCM (252.6 kJ/kg, Table 1) than for film (32.46 kJ/kg). This is why the product temperature remains lower during the first hour in the configuration with bulk PCM (Figure 7b) than in the configuration with film (Figure 7d). The performance of these configurations using bulk PCM and film 15% TD is shown in Table 5, where better performance is observed for the configuration using bulk PCM.

Table 5. Performance in terms of maintaining the temperature of a test product during heating

| | Bulk PCM (TD) | | Film 15% TD | |
| --- | --- | --- | --- | --- |
| | NUM | EXP (3 repetitions) | NUM | EXP (3 repetitions) |
| (min) | 32.4 | 31.5; 30.2; 31.3 | 19.5 | 19.2; 20.0; 19.3 |
| (min) | 45.2 | 46.7; 45.3; 46.3 | 30.8 | 30.0; 31.5; 30.5 |

## *3.2. Using the model to test different packaging configurations with PCM*

In this section, the model is used as a tool to explore different PCM phase change temperatures and packaging configurations.

### 3.2.1 Variation of phase change temperature in bulk conditions

The question of the ideal phase change temperature is important for this application: should it be lower than the threshold storage temperature with the risk of freezing the product, or higher to better resist to external heat input? The behavior of bulk PCM at different phase change temperatures *Tf* 1.83, 3.83, 5.83, 7.83, 9.83 and 11.83 °C has been simulated with the model. Except the change for *Tf*, these fictional materials are assumed to have the same properties as TD (enthalpy, density, conductivity, heat capacity) and the same ambient temperature (Ta = 20 °C) as in experimental study was considered. Figure 8 shows that the phase change plateau is longer with a higher *Tf*. This is because the increase in *Tf* reduces its difference from the ambient temperature, thus reducing the external heat flux during phase change. This change in the level and duration of phase change has an important impact on product behavior.

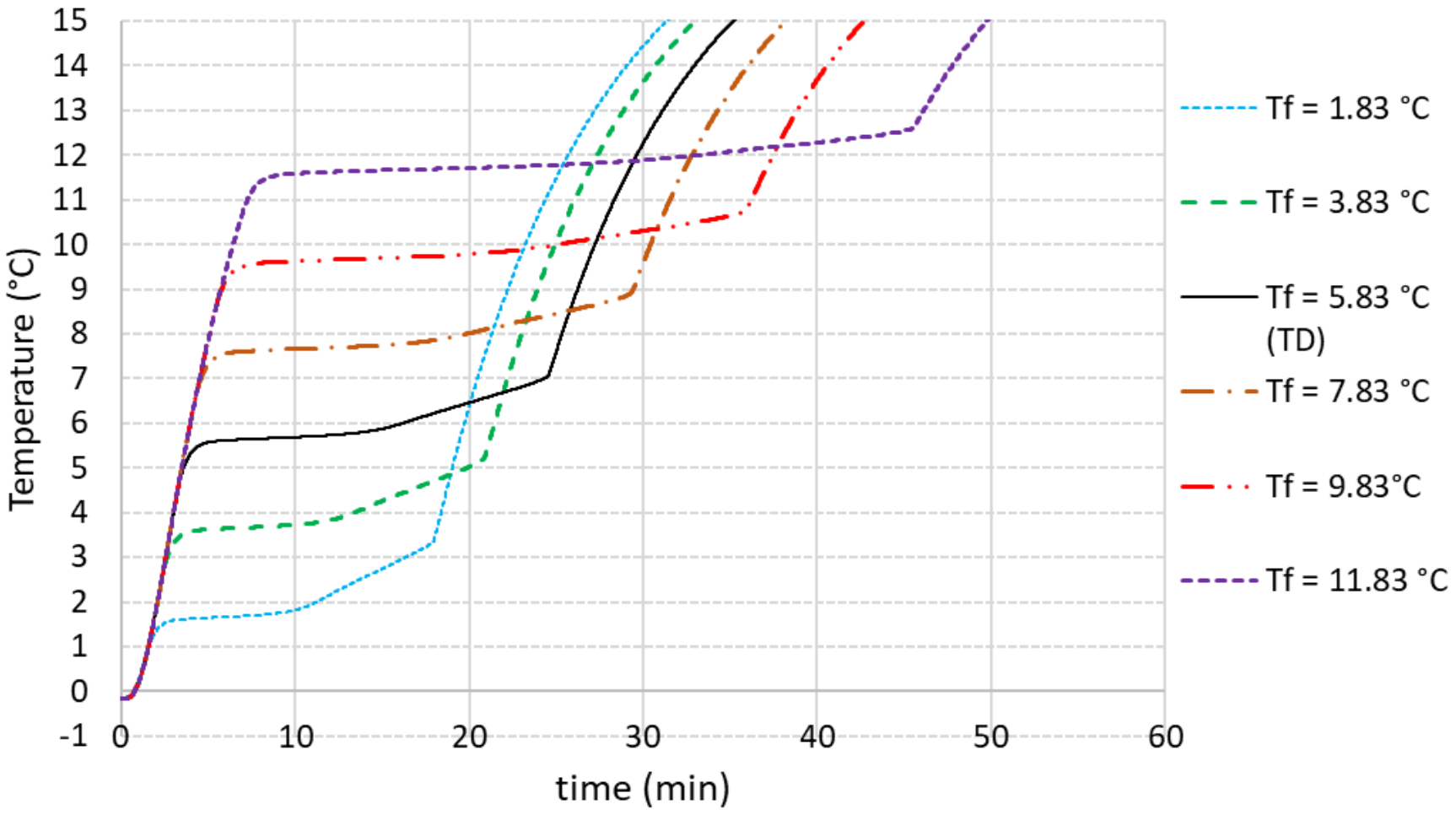

Figure 8: Temperature evolution of bulk PCM during heating with different phase change temperature *Tf* (Ta= 20 °C)

Figure 9 shows the temperature evolution of test product during the heating process with different phase change temperatures *Tf*. The lowest phase change temperature (1.83 °C) maintains the temperature lower than 2 °C for the first 25 minutes during the phase change, after which the product temperature rises sharply. For each curve, two temperature increase dynamics could be observed: a lower rate during the phase change and a higher rate after the phase change.

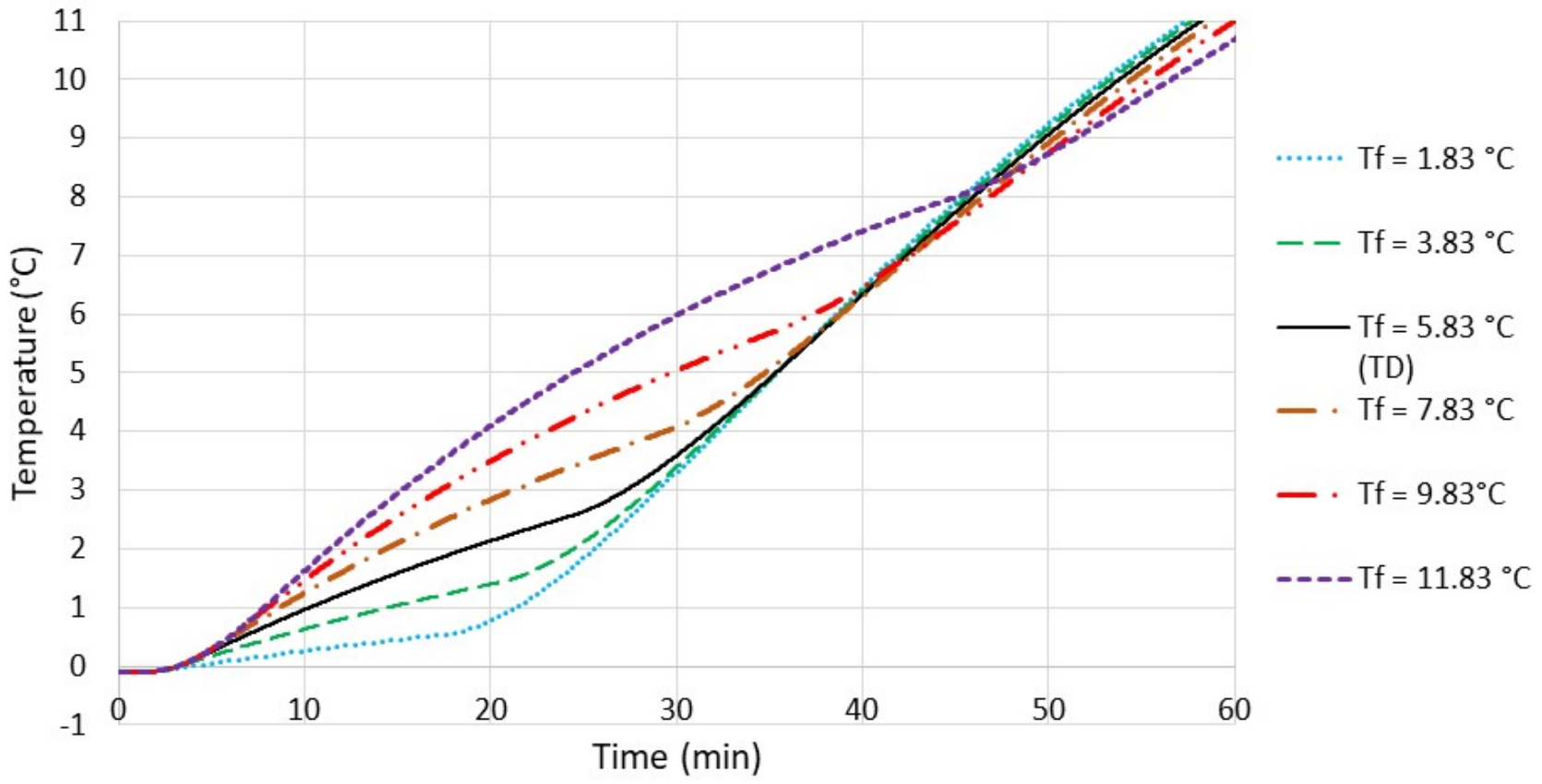

Figure 9: Temperature evolution of test product during heating with different phase change temperatures $Tf$ (Ta = 20 °C)

In order to identify the best range of the phase change temperatures $Tf$, the performance criteria, and , were presented in function of $Tf$ in Figure 10 and summarized in Table 6. A higher ambient temperature (Ta =30 °C) was also investigated. The best performance for a 4 °C threshold is obtained for the $Tf$ range between 0 and 6 °C: the PCM integrated packaging could keep the product temperature lower than 4 °C for 32 minutes for a temperature break at 20 °C and for 22 minutes for a temperature break at 30 °C. For $Tf$ higher than 6 °C, the performance reduces rapidly. For an 8 °C threshold, a different behavior was observed: the best $Tf$ range for Ta = 20 °C is between 9 °C and 11 °C and for Ta = 30 °C, the performance is almost the same for the studied range of $Tf$ (between 0 and 12 °C). The unusual behaviour of the red curves (Ta = 30 °C) versus the blue curves (Ta = 20 °C) arises from the larger temperature difference between the ambient air and the system (PCM + product), which dominates over the difference between the phase-change temperature $Tf$ and the threshold temperature. By combining the results from the two ambient conditions, the optimal $Tf$ temperature range is [0 °C, 6 °C] for a 4 °C threshold, and [9 °C, 11 °C] for an 8 °C threshold.

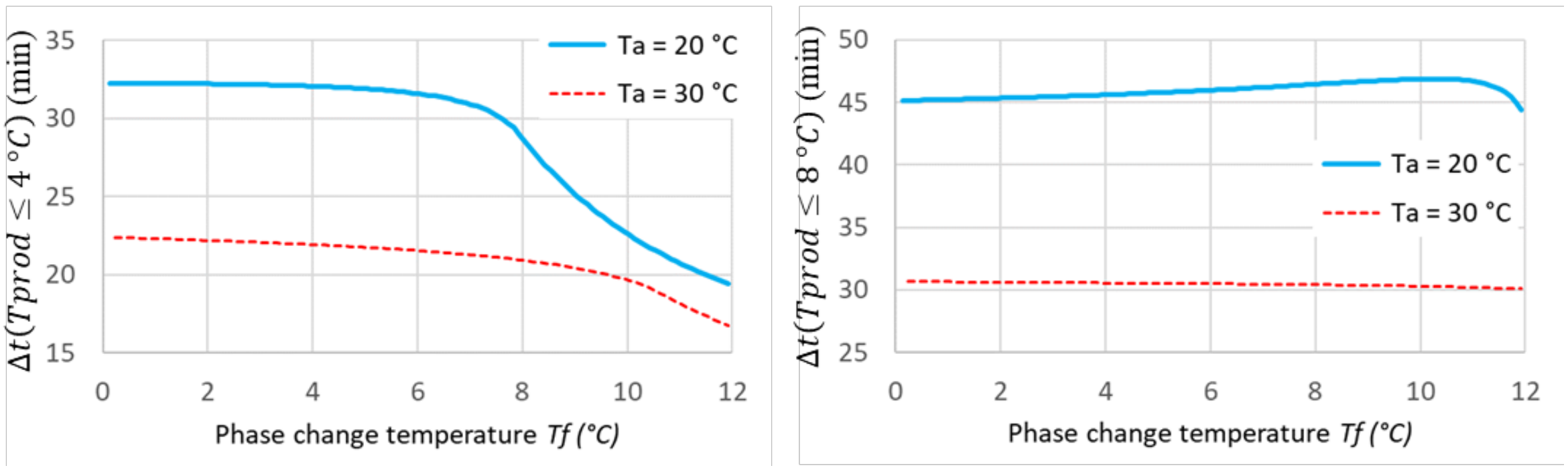

Figure 10: Performance in terms of maintaining the temperature of a test product during heating in function of phase change temperature $Tf$, for two ambient temperatures 20 and 30 °C

Table 6: Optimal phase change temperature $Tf$ range

| | Best $Tf$ range (Ta = 20 °C) | Best $Tf$ range (Ta = 30 °C) | Combine |
|---|---|---|---|
| Threshold of 4 °C | [0 °C, 6 °C] | [0 °C, 6 °C] | [0 °C, 6 °C] |
| Threshold of 8 °C | [9 °C, 11 °C] | [0 °C, 12 °C] | [9 °C, 11 °C] |

### 3.2.2 Test of new designs using two PCM films and air gap

In this section, the impact of different packaging designs on their ability to maintain product temperature was investigated. The model was used to test various configurations with PCM films not yet studied experimentally. These configurations, from 2 to 7, are presented in Figure 11. Configuration 1, which contained a 15 % TD film, corresponds to the one studied experimentally (cf. section 3.1). Configurations from 2 to 6 correspond to different designs using PCM films. Configuration 7 represents a system without the PCM wall which was replaced by an air layer.

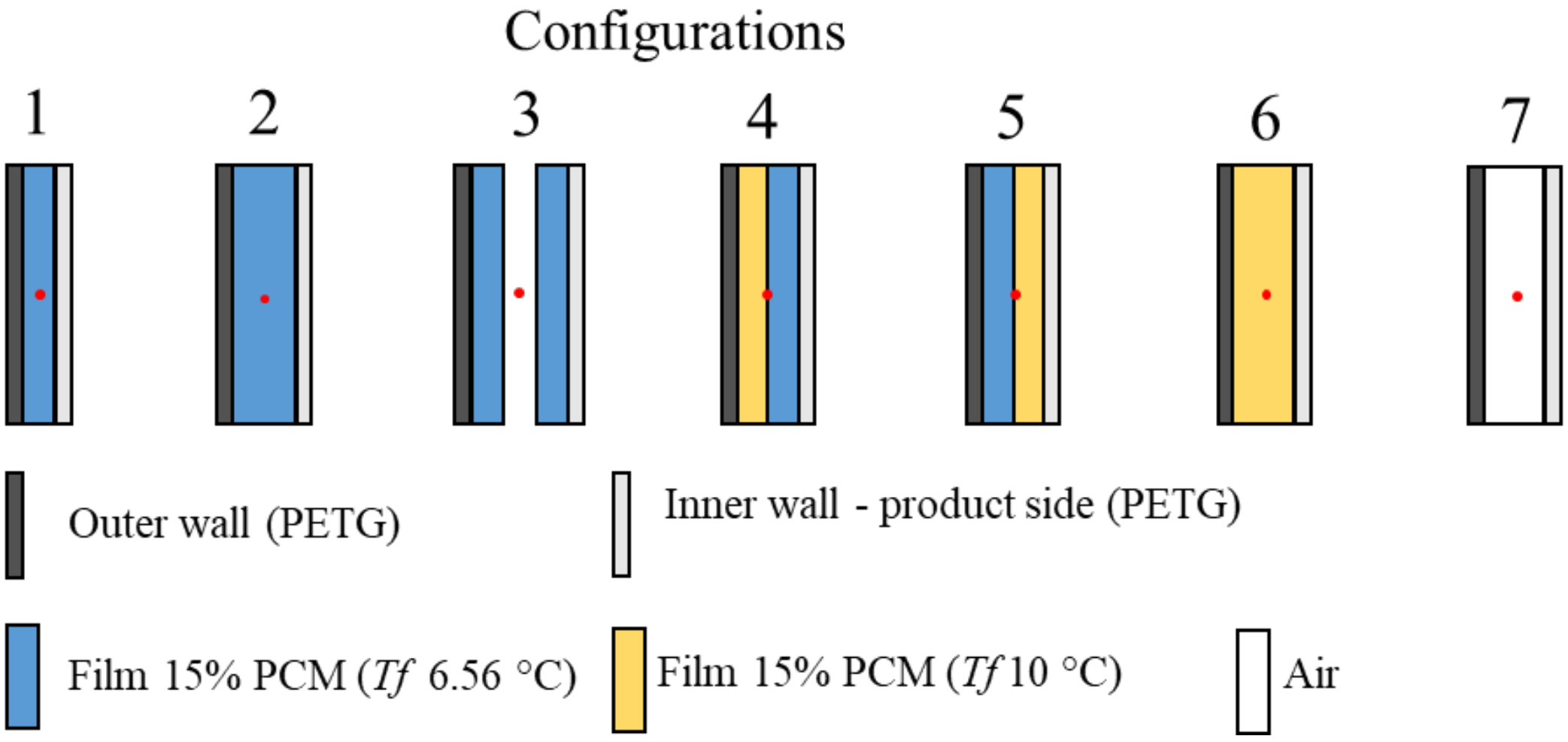

Figure 11: New packaging configurations using PCM films

a) Use of double-thickness film (configuration 2)

One design option is to increase the quantity of PCM: configuration 2 using a double-thickness film (4 mm) contains twice the amount of stored energy compared with that using one “normal” film (2 mm, configuration 1). As shown in Figure 12a, the phase change plateau is twice as long in configuration 2 as in configuration 1. This allows a significant slowdown of the product’s temperature increase during a temperature break (Figure 12b).

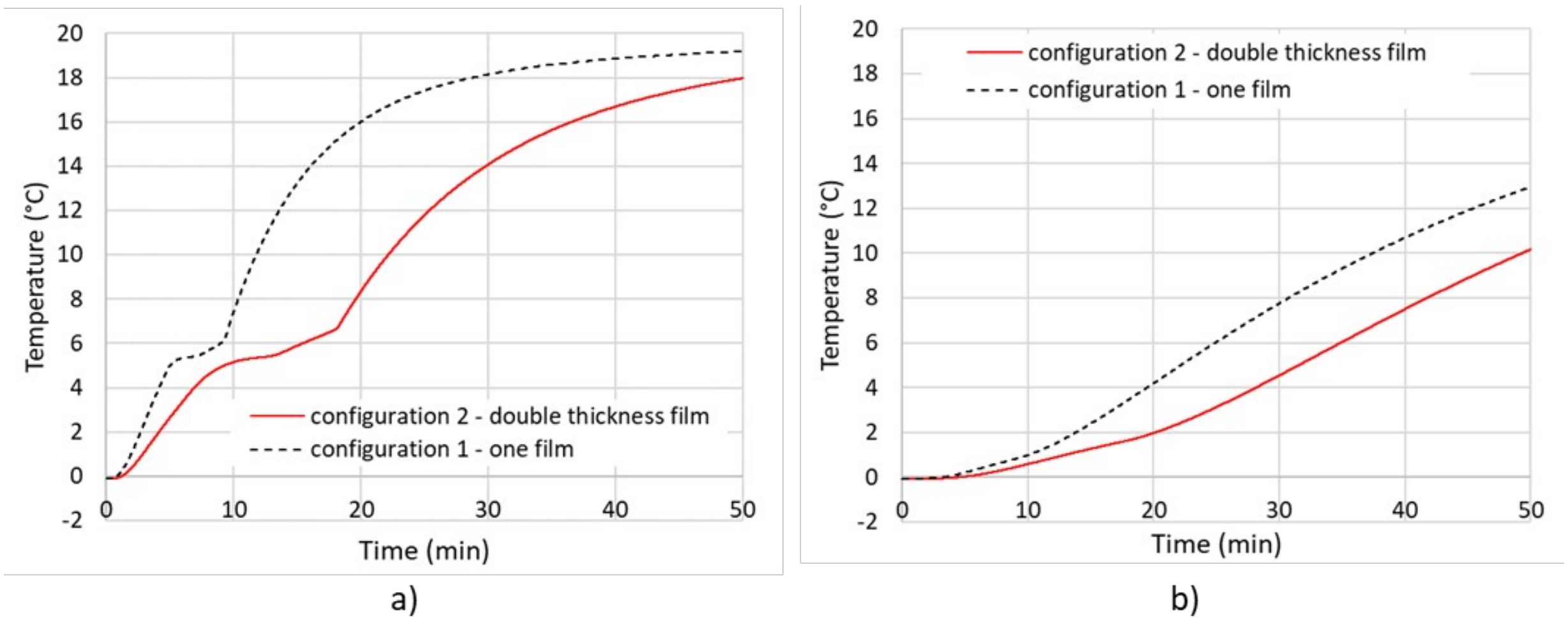

Figure 12: Effect of using double-thickness film on the temperature evolution at the middle of the wall (a) and of product (b)

### b) Use of an air gap (configuration 3)

Configuration 3 uses 2 films 15 % TD separated by an air gap of the same thickness which provided an additional layer of insulation. Figure 13a shows the temperature evolution at the middle of the wall (red points on Figure 11) of configurations 2 and 3 during a heating process at 20 °C. Compared to configuration 2 (same quantity of PCM but without air gap), the addition of an air gap has little effect on the thermal behaviour of the wall. Two plateaux are observed for configuration 3. The first plateau corresponds to the phase change of the outer film, while the second corresponds to the phase change effect of the inner film, which is ‘shifted’ due to the air gap. Figure 13b shows that the use of an air gap improves performance in maintaining product temperature only slightly; moreover, it requires additional volume.

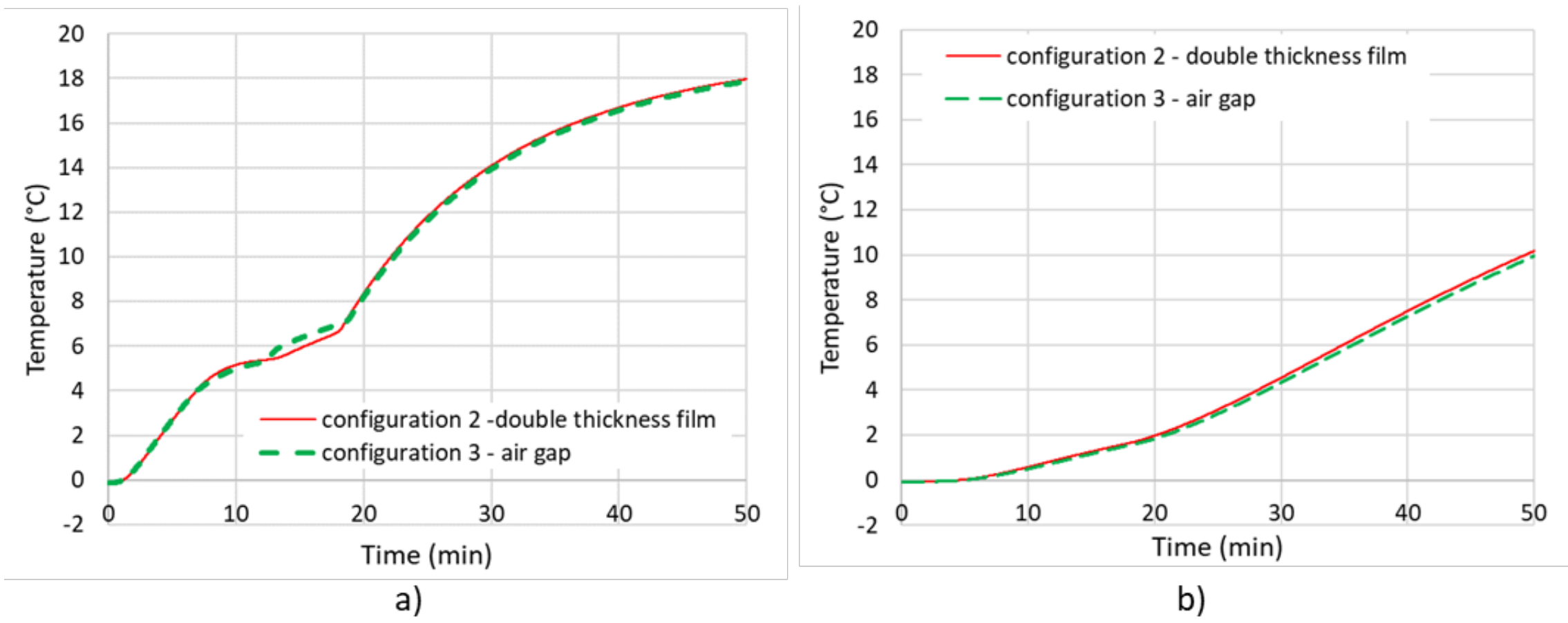

Figure 13: Effect of using an air gap on the temperature evolution at the middle of the wall (a) and of product (b)

### c) Modification of phase change temperature (configurations 4, 5 and 6)

Another option for design modification consists in using PCM of different phase change temperatures $Tf$. Previous section (3.2.1) has shown that for a threshold of 4 °C, the best $Tf$ range is [0 °C, 6 °C] while for a threshold of 8 °C, the best $Tf$ range is [9 °C, 11 °C]. Three configurations containing the same quantity of PCM as configuration 2, but with different $Tf$ values (6.56 °C and 10 °C), were tested. Configurations 4 and 5 used two films, one with $Tf$ = 6.56 °C and the other with $Tf$ = 10 °C. In configuration 4, the film with $Tf$ = 10 °C was positioned next to the outer wall. The film order was reversed for configuration 5. Configuration 6 used a double-thickness film with $Tf$ = 10 °C. Figure 14 shows the temperature evolution at the middle of the wall (left) and of the product (right) for configurations 4, 5 and 6, in comparison with configuration 2. For configurations 4 and 5, although some differences are observed in the temperature behavior at the middle of the wall, two phase change plateaux at approximately 6 and 10 °C are detected, and the product temperature behaviour is similar. The change in behaviour is more pronounced in configuration 6, where the use of a higher phase change temperature ($Tf$ = 10 °C) results in a longer plateau. However, this plateau appears later (at 17 min), whereas the phase change plateau for configuration 2 ($Tf$ = 6.56 °C) begins at 8 min.

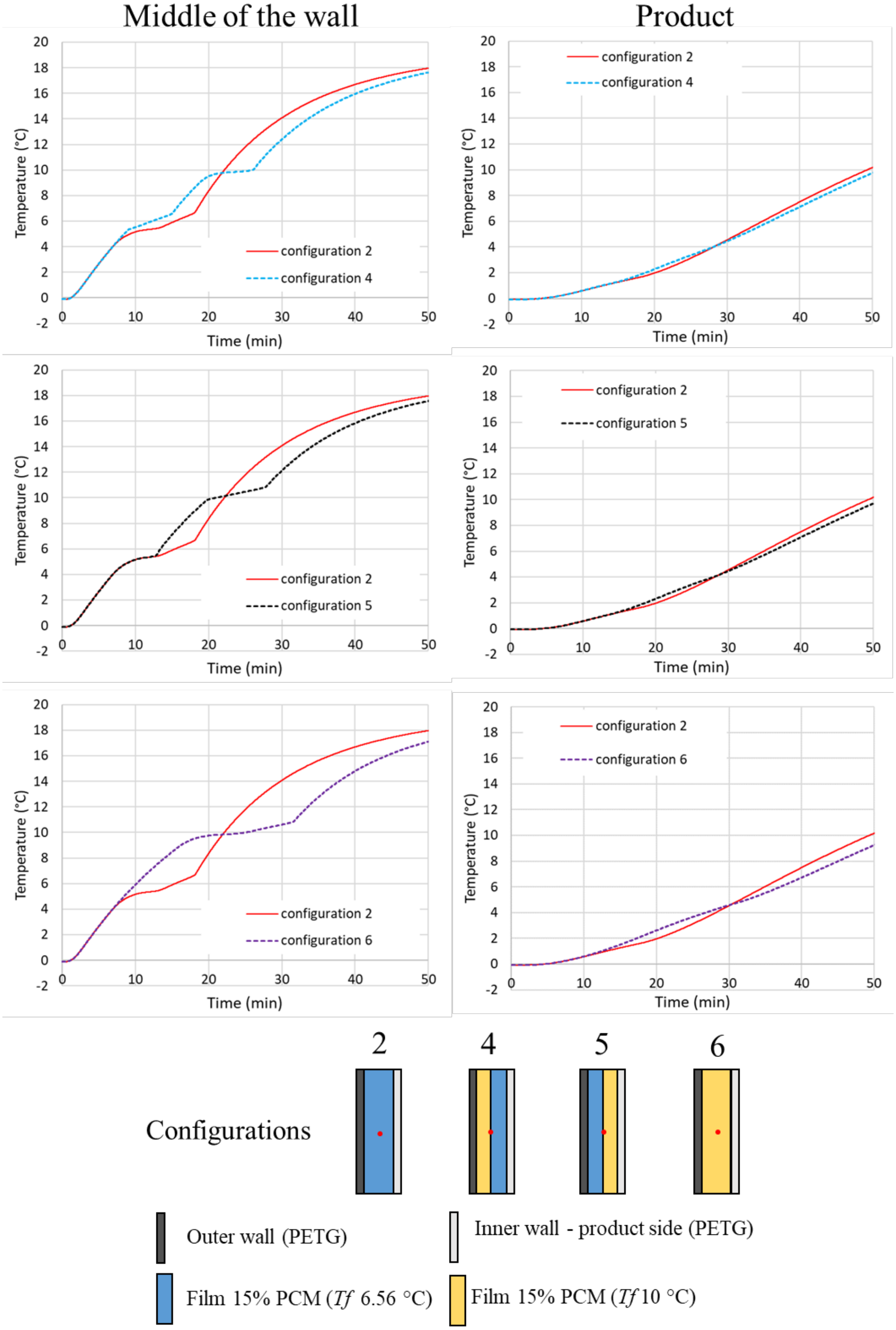

Middle of the wall
Product
Temperature (°C)
Time (min)
configuration 2
configuration 4
Temperature (°C)
Time (min)
configuration 2
configuration 4
Temperature (°C)
Time (min)
configuration 2
configuration 5
Temperature (°C)
Time (min)
configuration 2
configuration 5
Temperature (°C)
Time (min)
configuration 2
configuration 6
Temperature (°C)
Time (min)
configuration 2
configuration 6
Configurations
2
4
5
6
Outer wall (PETG)
Inner wall - product side (PETG)
Film 15% PCM (*Tf* 6.56 °C)
Film 15% PCM (*Tf* 10 °C)

Figure 14: Effect of changing phase change temperature on the temperature evolution at the middle of the wall and of product

### d) Performances of studied configurations

The performance in maintaining product temperature under 4 °C and 8 °C of different configurations is reported in Table 7. Compared with configuration 1 (single film), using a double-thickness film (configurations 2 and 6) or two films (configurations 3, 4 and 5) significantly increases the conservation time. Using an air gap (configuration 3) slightly increases the conservation time for both threholds of 4 and 8 °C. Using a PCM with a higher $Tf$ (configurations 4, 5 and 6) increases the performance in maintaining the product below the 8 °C threshold, while the performance in keeping the product below the 4 °C threshold is slightly affected. Configurations 4 and 5, which use two phase change temperatures, show a good compomise in term of conservation time for both threholds. The performance of configuration 7 without PCM in terms of maintaing product temperature is significantly lower than that of the other configurations using PCM.

The practically issues of different designs are shown in Table 7. For configurations using PCM (1, 2, 3, 4, 5 and 6), it needs to be conditioned (cooled below its phase change temperature) before use; this issue is indicated by a “C”. Concerning the cycle stability, Zeng, Shu et al. (2025) tested tetradecane integrated materials and observed that they were stable after 100 thermal cycles of melting and solidification. For configurations with an air gap (3 and 7), the packaging requires reinforcement through additional structural elements; this issue is indicated by an “S”.

Finally, the additional cost must be considered for configurations using PCM. This cost increases when larger amounts of PCM are used, as in configurations 2, 3, 4, 5, and 6. For large quantities of PCM with moderate purity, offers from Chinese suppliers typically range from $1 to $10 per kilogram, whereas offers from European suppliers for small quantities (< 1 kg) with standard purity range from $100 to $700 per kilogram.

Table 7: Performance of different configurations

| *Configuration* | 1 | 2 | 3 | 4 | 5 | 6 | 7 |
| --- | --- | --- | --- | --- | --- | --- | --- |
| (min) | 19.5 | 28.2 | 28.9 | 28.1 | 28.0 | 26.8 | 11.1 |
| (min) | 30.8 | 41.8 | 42.6 | 43.3 | 43.4 | 45.0 | 21.3 |
| Practicality issues | C | C | C+S | C | C | C | S |
| Cost | ↗ | ↗↗ | ↗↗ | ↗↗ | ↗↗ | ↗↗ | = |

To evaluate the use of PCM in packaging under realistic conditions, the model was applied to compare the performance of two configurations, 4 (with PCM) and 7 (PCM replaced by an air layer), over a 5-hour period, from 11:00 to 17:00, on two typical winter and summer days in France (Figure 15). This situation corresponds to a temperature break that can occur in the cold chain, for example when a product remains at a loading dock before being placed in a refrigerated truck. According to the French Ministry of Agriculture, such a temperature break must not exceed 30 minutes. The results highlight the potential of PCM to delay temperature rise within the product, particularly in summer: the time during which the product remained below 8 °C is 34 minutes in configuration 4, compared to 17 minutes in configuration 7. In winter, the rate of temperature increase is much lower due to cooler ambient temperatures.

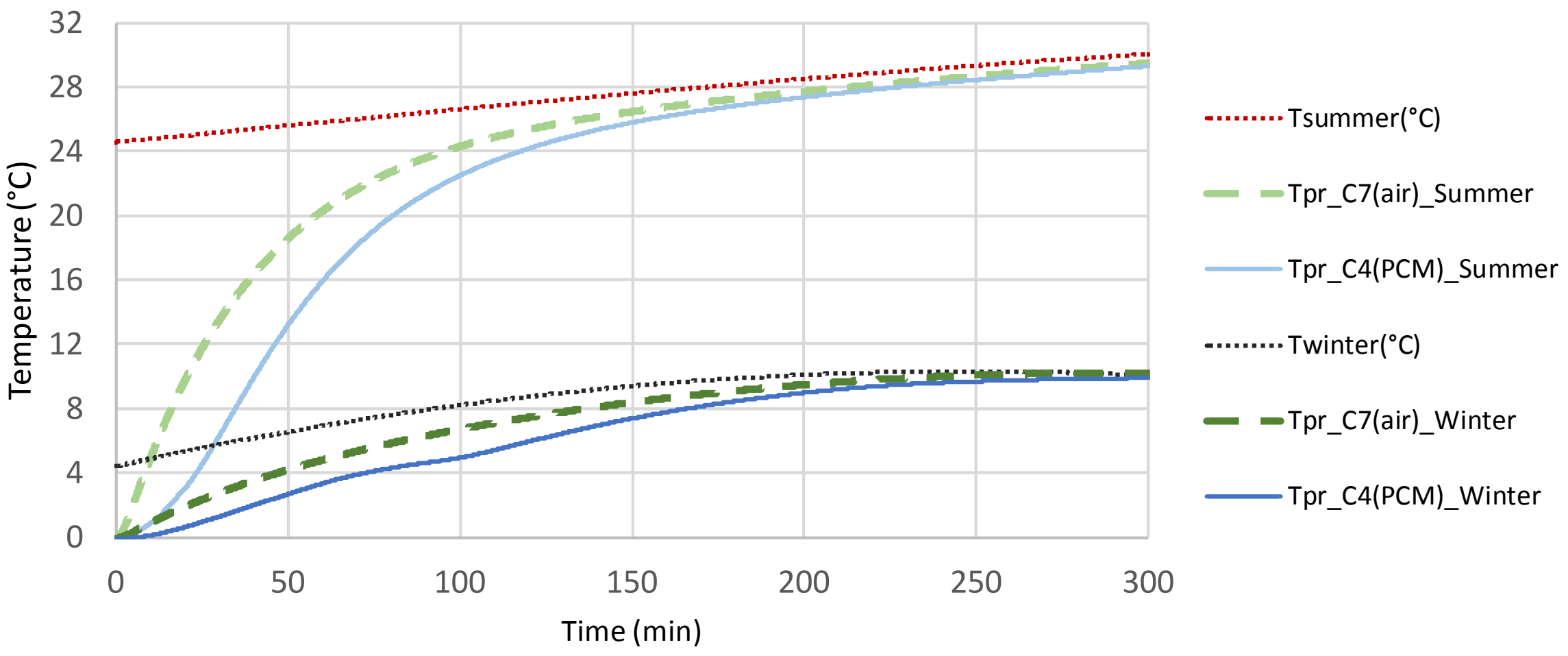

Figure 15: Evolution of product temperature for configuration C4 (with PCM) and C7 (PCM replaced by an air layer) during a temperature break in summer and winter conditions.

## 4. Conclusion

The integration of PCM improves the performance of food packaging in terms of keeping product temperature below a predefined threshold. this work addresses several issues through an experimentally validated thermal modelling for PCM in bulk, or microencapsulated in a starch film. The bulk PCM configuration offers better performance, but presents a significant risk of PCM leakage. The best-performing configurations were those with the highest stored energy and optimum melting temperature. The use of an air gap improves slightly the performance. The optimum melting temperature range depends on the temperature threshold and the ambient temperature. For a 4 °C threshold, the best phase change temperature range is from 0 to 6 °C while for an 8 °C threshold, the optimal phase change temperature range is from 9 to 11 °C. A greater amount of stored energy can be obtained by increasing the number or thickness of the films. Packaging designs using PCMs at different phase change temperatures can offer high potential for maintaining product temperature. This study has some limitations: the tests were conducted at laboratory scale and did not include long-term stability assessments. Future work could focus on evaluating the environmental impacts of the new packaging through life-cycle analysis, as well as testing alternative bio-based encapsulants under dynamic cold-chain conditions. The approach can be scaled to real packaging systems by updating the information related to the dimensions and properties of the packaging and the product, as well as the required performance, i.e., ensuring that the packaging provides sufficient thermal inertia to keep the product below a defined temperature threshold during a temperature break of specified duration and ambient conditions. An economic analysis, balancing the additional material cost against the value of the product preserved during temperature breaks, could be conducted to assess the economic viability of this technology.